\documentclass[
reprint,
superscriptaddress,
amsmath,
amssymb,
aps,
longbibliography,
pra,
showpacs,
floatfix
]{revtex4-1}
\usepackage[colorlinks=true,linkcolor=blue,citecolor=blue,urlcolor=blue]{hyperref}% add hypertext capabilities
\usepackage{graphicx}% Include figure files
\usepackage{xcolor} 

\usepackage{tabularx}% better tables
\usepackage{multirow}
\usepackage{braket}
\usepackage{bm}
\usepackage{comment}% comment multiple lines

\usepackage{pifont}

\begin{document}

\title{The electric toroidal monopole as an order parameter for chirality; from model clusters to crystalline tellurium}

\author{Masaki Kato}
\thanks{These authors contributed equally to this work.}
\affiliation{Research Center of Integrative Molecular Systems, Institute for Molecular Science, Okazaki, Aichi 444-8585, Japan}
\author{Alex Hallett}
\thanks{These authors contributed equally to this work.}
\affiliation{Department of Materials, ETH Zurich, CH-8093 Zurich, Switzerland}
\author{Carl P. Romao}
\affiliation{Department of Materials, Czech Technical University in Prague, Trojanova 13, 120 00 Prague, Czech Republic}
\author{Sayantika Bhowal}
\affiliation{Department of Physics, Indian Institute of Technology Bombay, Powai, 400076 Mumbai, India}
\author{Nicola Spaldin}
\email[Corresponding author:]{nicola.spaldin@mat.ethz.ch}
\affiliation{Department of Materials, ETH Zurich, CH-8093 Zurich, Switzerland}

\date{\today}

%%%%%%%%%%%%%%%%
%%% Abstract %%%
%%%%%%%%%%%%%%%%

\begin{abstract}
We investigate the suitability of various definitions of the monopole of the electric toroidal dipole moment, $G_0$, as an order parameter for chirality. Using both simple two-dimensional clusters and bulk crystalline tellurium as model systems, we calculate the values of $G_0$ from a cartoon model and using density functional theory. We show that the value of $G_0$ has opposite sign and equal magnitude for opposite enantiomers. We find, however, that on constructing pathways that switch between the opposite enantiomers without passing through an achiral configuration, the usual definitions yield a zero value even for chiral structures. We introduce an extended definition that is always non-zero in the chiral state, and provide physical justification for its form.
\end{abstract}

\maketitle

%%%%%%%%%%%%%%%%%%%%
%%% Introduction %%%
%%%%%%%%%%%%%%%%%%%%

\section{Introduction}
Chiral objects were defined in 1894 by Lord Kelvin \cite{Thomson:1894} to be those that  cannot be superimposed on their mirror images by any rotation. Chirality has long been relevant in biology and chemistry because of the chiral nature of the molecular building blocks of life, as well as in high-energy physics, where it describes the handedness of elementary particles. It has recently attracted renewed attention in solid-state physics following the identification of intriguing properties associated with chiral electronic states such as Weyl fermions \cite{felser2023topology}, chiral spin textures such as magnetic skyrmions \cite{Muehlbauer_et_al:2009} and chiral quasiparticle excitations such as chiral phonons \cite{Ueda2023}. 
 
The point group symmetry of an object indicates whether it is chiral or achiral, with a necessary and sufficient condition for structural chirality being the absence of improper rotation symmetries, which combine spatial inversion with rotation. Yet, despite the ease of identifying whether an object is chiral or achiral, a well-defined parameter is lacking for quantifying the \textit{amount} of chirality, and in turn for determining whether one object is more or less chiral than another. The potential usefulness of such a parameter is clear from comparing chirality with polarity, which occurs in objects with at least one direction along which all mirror symmetries are broken. In the case of insulating polar solids, the modern theory of polarization \cite{Resta:1993,King-Smith/Vanderbilt:1993,spaldin2012beginner} rigorously defines the electric polarization. The spontaneous polarization vector, $\mathbf{P}$, defined to be the polarization difference between the polar structure and a reference centrosymmetric structure, provides a quantitative measure of the degree and direction of symmetry breaking in the polar structure, allowing evaluation of the amount of charge flowing through an external circuit on polarization switching, as well as the charge on sample surfaces. In addition, $\mathbf{P}$ serves as the order parameter for proper ferroelectric transitions between non-polar and polar phases. An analogous theory for {\it chiralization}, that is the amount of chirality per unit volume, would clearly be desirable \cite{Spaldin:2026}, particularly in light of recent experimental progress in controlling chirality using electromagnetic fields \cite{huck1996dynamic, hayashida2021observation, romao2023phonon, fava2024phonon, zeng2025photo, ueda2025tuningchiralityamplitudeultrafast}.

\begin{figure}[h]
    \begin{center}
        \includegraphics[width=8.5cm]{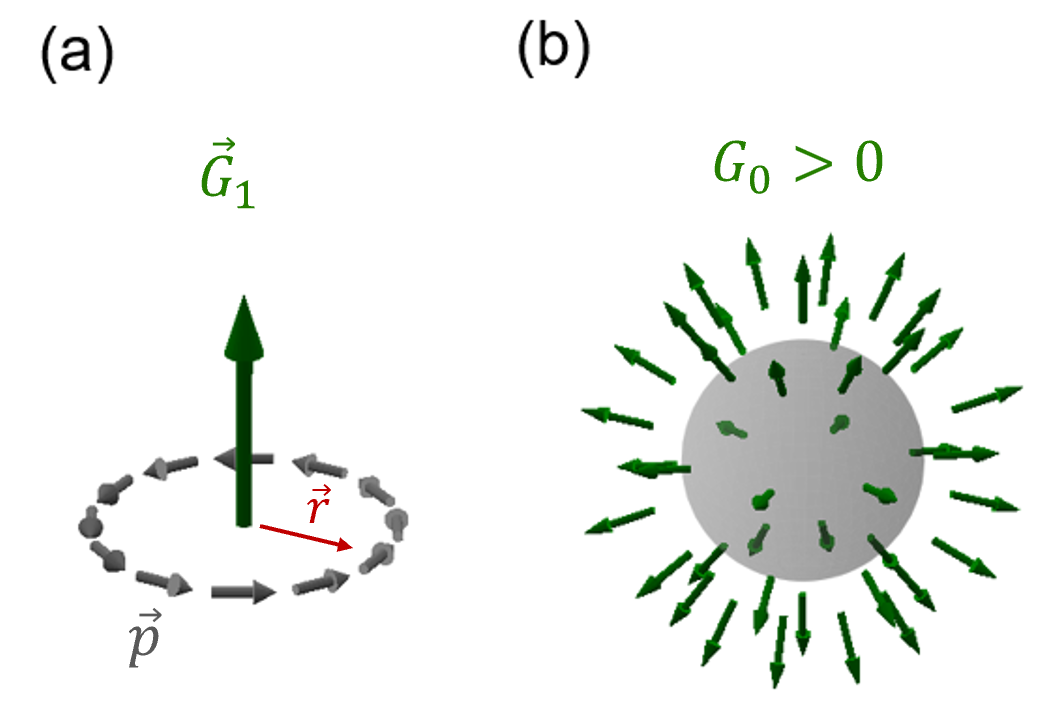}
        \caption{(a) An electric toroidal dipole ($\mathbf{G}_1$, green arrow), constructed out of a ring of electric dipoles (gray arrows). The system possesses one mirror symmetry, coinciding with the plane of the ring. (b) A positive electric toroidal monopole  ($\mathbf{G}_0$), defined as the divergence of electric toroidal dipole moments.}
        \label{fig:ETD_GO_schematic}
    \end{center}
\end{figure}
Several chirality measures have been introduced over the last decades that describe the degree of chirality of a crystal or molecule in terms of its atomic displacements from an achiral reference structure \cite{buda1992hausdorff, Zabrodsky1995, Fecher2022, gomez2024pros}. Although conceptually helpful, they are not related to measurable bulk thermodynamic quantities. They are also difficult to implement in cases for which an achiral reference structure cannot be determined unambiguously, or when no continuous transition from one enantiomer to the other can be identified \cite{konak1978gyrotropic, gomez2024pros, bousquet2024structural}.
An intriguing alternative quantity -- the {\it monopole of the electric toroidal dipole moment}, $G_0$ \cite{oiwa2022rotation, kishine2022definition, hayami2023chiral, kusunose2024emergence, bousquet2024structural} -- has recently been proposed as it circumvents these issues. $G_0$, which is formally the zeroth order term in the multipole expansion of the electric toroidal dipole, $\mathbf{G}_1$, fulfills many of the requirements for a chiral order parameter: It is allowed by symmetry only in point groups corresponding to chiral crystals \cite{hayami2018classification, winkler2024standard}; in particular, it breaks space-inversion symmetry, while preserving time-reversal. In addition, it is a pseudoscalar, so the opposite signs of $G_0$ could represent opposite enantiomers. 

In this work, we evaluate the suitability of various definitions of $G_0$ as an order parameter for chirality. We begin with a review of the electric toroidal dipole expansion and the formal definition of the corresponding monopolar component. We then summarize the various expressions for $G_0$ found in the literature, which have the same symmetry as the formal definition and are more accessible to direct computation, and test them both for simple cartoon clusters and for a real chiral material, tellurium, Te. Our main findings are that $G_0$ indeed has opposite sign and the same size for opposite enantiomers, and is zero for achiral states, capturing some important aspects of chirality. However, $G_0$ is also sometimes zero for chiral structures. In particular when two opposite enantiomers are interconverted along a path that remains chiral, there is always an intermediate chiral structure for which $G_0 = 0$. Since it is always possible, at least hypothetically, to convert between two enantiomers by shifting the atoms in a way that the intermediate structures remain chiral, whereas a pseudoscalar can only change sign by passing through zero, this suggests that $G_0$, and indeed any pseudoscalar quantity, cannot be a complete chirality measure. We close by motivating a form for a two-component order parameter that circumvents this ``false-zero'' problem. 

\section{Electric toroidal multipoles}

We begin by reviewing the concept of the electric toroidal dipole and its multipole expansion, as well as the various definitions of $G_0$ found in the literature.

\subsection{The electric toroidal dipole}

By analogy with the magnetic toroidal moment, the electric toroidal dipole moment, $\mathbf{G}_1$, can be described phenomenologically by a vortex arrangement of electric dipoles, $\mathbf{p}_i$, at positions $\mathbf{r}_i$ (see Fig.~\ref{fig:ETD_GO_schematic}):
\begin{equation}
\mathbf{G}_1 \propto \sum_i{ \mathbf{r}_i \times \mathbf{p}_i(\mathbf{r}_i)} \quad .
\end{equation}
For a continuous polarization $\mathbf{P}(\mathbf{r})$ within some volume $V$ it can be written as the bulk thermodynamic quantity \cite{dubovik1986axial, dubovik1990toroid}
\begin{align}
    \mathbf{G}_1 \propto \frac{1}{V}   \int_V \mathbf{r} \times \mathbf{P}(\mathbf{r}) \ d^3r \quad .
    \label{eq:etd_definition}
\end{align}
We note that $\mathbf{G}_1$ differs from the magnetic toroidal moment vector, $\mathbf{t} \propto \frac{1}{V}   \int_V \mathbf{r} \times \mu(\mathbf{r}) \ d^3r$, in that it is an axial vector, and is both time-reversal and space-inversion symmetric \cite{ederer2007towards}. Recently, an atomic-scale description of the electric toroidal dipole has also been introduced in terms of the polarization induced by the spin degrees of freedom \cite{hoshino2023spin}, resulting in the definition in terms of the orbital and spin angular momenta, $\mathbf{l}$ and $\mathbf{s}$:

\begin{align}
    \mathbf{G}_1 \propto \mathbf{l} \times \mathbf{s}  \quad .
    \label{eq:etd_definition}
\end{align}

The electric toroidal dipole (ETD) has been identified as a suitable order parameter for ferroaxial materials, which undergo a symmetry-lowering phase transition, often characterized by a rotational structural distortion, that breaks some mirror symmetries while preserving inversion \cite{hlinka2016symmetry, he2023optical, Bhowal/Spaldin_ETD:2024}. Ferroaxial materials, in turn, have been described as ``protochiral'', in the sense that a chiral structure results from breaking the remaining mirror symmetry. 

\subsection{Expressions for the electric toroidal multipoles}

Recognizing that the electric toroidal dipole moment is the dipolar term in an expansion of electric toroidal multipoles, other electric toroidal multipoles can then be defined according to the usual multipole expansion as
\begin{subequations}
\begin{align}
    \label{eq:etm_expansion}
    G_0 & \propto \frac{1}{V} \int_V  [\mathbf{r} \times \mathbf{P}(\mathbf{r})]   \ d^3r \\
    \label{eq:etq_expansion}
    \mathbf{G}_2 & \propto \frac{1}{V} \int_V  \nabla \cdot  [\mathbf{r} \times \mathbf{P}(\mathbf{r})] \otimes \mathbf{r} \ d^3r \\
    \mathbf{G}_3 & \propto \frac{1}{V} \int_V [\mathbf{r} \times \mathbf{P}(\mathbf{r})] \otimes \mathbf{r} \otimes \mathbf{r} \ d^3r \\
    \cdots \nonumber
\end{align}
\end{subequations}
and so on.

Alternatively, the electric toroidal multipoles can be written in a basis of real spherical harmonics ($Y_{\ell m}$) as: \cite{hayami2018microscopic}
\begin{align}
    G_{\ell m} = \frac{C_{\ell}}{\ell +1} \frac{1}{V} \int_V  [\mathbf{r} \times \mathbf{P}(\mathbf{r})] \cdot \nabla r^{\ell} Y_{\ell m} (\hat{\mathbf{r}})  \ d^3r 
    \label{eq:etm_harmonics}
\end{align}
where $\ell$ and $m$ are the azimuthal and magnetic quantum numbers and $C_\ell$ is a normalization constant. 

\subsection{The electric toroidal monopole}

While in principle the electric toroidal monopole, $G_0$, can be calculated directly from Eqns.~\ref{eq:etm_expansion} or \ref{eq:etm_harmonics}, an alternative definition of $G_0$, which is particularly convenient to calculate, has recently been introduced \cite{inda2024quantification}:
\begin{align}
\tilde{G}_0 & \propto \sum_n \ \mathbf{r}_n \cdot \mathbf{G}_1(\mathbf{r}_n) \quad .
\label{eq:site_G0}
\end{align}
Here $\mathbf{r}_n$ are atomic position vectors, for example of the atoms within a unit cell, and $\mathbf{G}_1(\mathbf{r}_n)$ are electric toroidal dipoles at those atomic sites, which can be extracted from the local atomic orbital and spin angular momenta using  Eqn.~\ref{eq:etd_definition}. This quantity is non-zero when electric toroidal dipoles are arranged in a ``hedgehog'' pattern, and has opposite sign for inward and outward pointing electric toroidal dipoles, as shown in Fig.~\ref{fig:ETD_GO_schematic}(b). We note that $\tilde{G}_0$ is formally the trace of the electric toroidal quadrupole tensor rather than a true monopole, simplifying its definition in periodic systems.

%%%%%%%%%%%%%%%
%%% Methods %%%
%%%%%%%%%%%%%%%

\section{Methods}
Our density-functional theory (DFT) calculations for tellurium are performed using the plane-wave-based projector augmented wave (PAW) method \cite{Bloch1994, Kresse1999} as implemented in the Vienna ab initio simulation package (VASP) \cite{Kresse1993, Kresse1996}. The exchange and correlation are described within the local density approximation (LDA), and we use the provided Te PAW potential with $5s^2$ and $5p^4$ valence electrons. We expand the wavefunctions up to a kinetic energy cutoff of 450 eV, and sample the Brillouin zone (BZ) of Te using a $12\times12\times12$ $\Gamma$-centered k-point mesh. We follow the procedure of Refs.~\cite{Cricchio2009, Bultmark2009, Cricchio2010} to extract the multipoles $w^{k p r}_t$ from the  DFT-calculated density matrix $\rho_{lm,l'm'}$. Here  $k$, $p$, $r$, and $t$ denote the spatial index, spin index ($p=0$ for charge and $1$ for spin multipoles), tensor rank ($r$ ranges from ${ | k - p |}$ to ${ k + p }$), and tensor component ($t$ ranges from ${ -r}$ to ${ r }$), respectively. The spherical tensor $w^{1 1 1}_t \propto (\vec l \times \vec s)$ \cite{Laan1995} represents the atomic-site electric toroidal dipole \cite{hoshino2023spin}. Since the ETD is inversion symmetric, only even terms ($l+l'=$ even) in the density matrix $\rho_{lm,l'm'}$ contribute to the $w^{1 1 1}_t$ multipole.

%%%%%%%%%%%%%%%
%%% Results %%%
%%%%%%%%%%%%%%%

%%% Demonstrate continuous distortion of Te %%%

\section{Results}

\subsection{Model}

\begin{figure}[ht!]
        \includegraphics[width=0.3\textwidth]{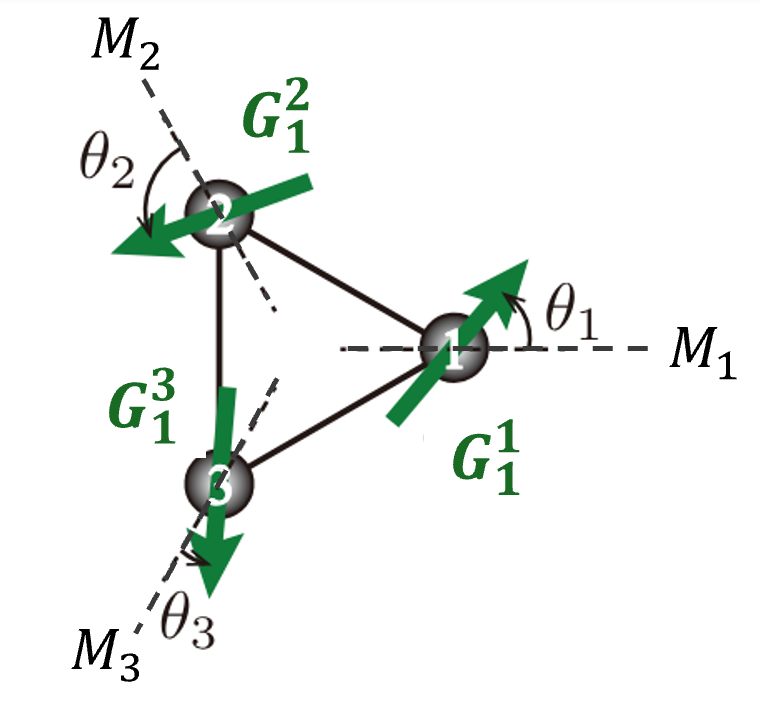}
       
 \caption{The electric toroidal dipoles, $\mathbf{G}_1^i$, form angles  $\theta_i$ with their corresponding mirror planes $M_i$ (dashed lines). All mirror planes must be broken in order to have a chiral configuration. }
        \label{fig:triangular_cluster}
\end{figure}

\begin{figure*}[ht!]
    \begin{center}
        \includegraphics[width=1\textwidth]{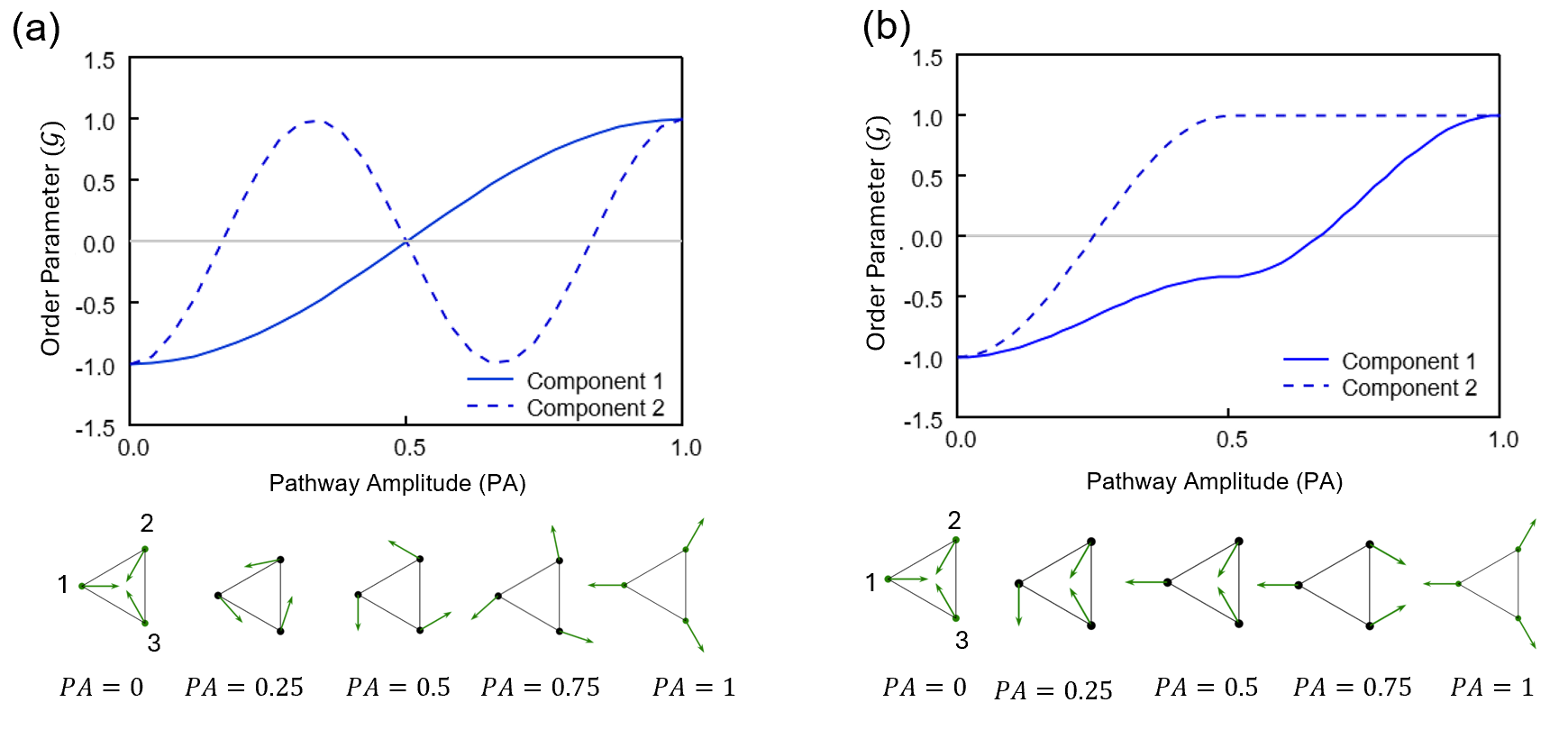}
 \caption{Plots of the two-component chiral order parameter $\mathcal{G}$ for two different pathways through which the electric toroidal dipole moments go from an inward-oriented monopole configuration to an outward-oriented monopole. Component (1) is plotted as a solid line, and component (2) as a dashed line. The electric dipole configurations for various pathway amplitudes ($PA$) are illustrated below each plot. (a) Pathway~(1) corresponds to rotating the electric toroidal dipole on each site simultaneously; that is,  $\theta_1 = \theta_2 = \theta_3 = \theta$ while $\theta$ changes  from $0$ to $\pi$, passing through an achiral configuration when $\theta = \pi/2$, where both components of $\mathcal{G}$ are equal to zero. (b) Pathway~(2) never passes through an achiral configuration. Site~1 is rotated from 0 to $\pi$  while sites (2) and (3) are held fixed. Sites~(2) and~(3) are then rotated in opposite  directions simultaneously, varying from $0$ to $\pi$, ending in an outward monopole configuration. For this chirally connected pathway, the two components of $\mathcal{G}$ are never simultaneously zero. } 
        \label{fig:complex_chirality_measure}
    \end{center}
\end{figure*}

We begin by testing the expression for  $\tilde{G}_0$ of Eqn.~\ref{eq:site_G0} for a simple model system consisting of three equal, in-plane electric toroidal dipoles, ${\mathbf{G}}_1^1$, ${\mathbf{G}}_1^2$, and ${\mathbf{G}}_1^3$, at the corners of an equilateral triangle as shown in Fig.~\ref{fig:triangular_cluster}. We take the proportionality constant to be 1, and report  $\tilde{G}_0$  in units of the length of each ETD times the distance from the center to a corner of the triangle. This system has two enantiomorphic chiral configurations, one where the ETDs point towards the center of the triangle ($\tilde{G}_0 = -1$), and the other where the ETDs point away from the center of the triangle ($\tilde{G}_0 = +1$). In  Fig.~\ref{fig:complex_chirality_measure}(a) we track the evolution of $\tilde{G}_0$ (solid line) as we convert between the two enantiomers by rotating each ETD clockwise by the same amount. The pathway is shown schematically below the plot in Fig.~\ref{fig:complex_chirality_measure}(a). When the pathway amplitude ($PA$) is equal to 0.5, the ETDs are perpendicular to the line joining their axis to the center of the triangle, resulting in an achiral configuration. We see that $\tilde{G}_0$ evolves smoothly from one chiral limit to the opposite value, passing through zero at the achiral point. Therefore, for this pathway, $\tilde{G}_0$ appears to meet the necessary conditions for a chiral order parameter.  


We now track  $\tilde{G}_0$ for a second pathway in Fig. ~\ref{fig:complex_chirality_measure}(b), in which we first fix ${\mathbf{G}}_1^1$ while rotating  ${\mathbf{G}}_1^2$ and ${\mathbf{G}}_1^3$ into their positions in the opposite enantiomer, and then rotate ${\mathbf{G}}_1^1$  inwards to the center of the triangle. We can see by symmetry that the system remains chiral along the entire pathway. However, since $\tilde{G}_0$ is a pseudoscalar, it must change sign along the path, which it can only do by going through zero. This pathway contains a ``false zero."

To circumvent this false-zero problem, we introduce a two-component chirality measure, $\mathcal{G}$, where the first component is the $\tilde{G}_0$ described above, and the second component vanishes if and only if the system is achiral. We again use the equilateral triangle of ETDs to illustrate the construction and label the angles between $\mathbf{G}_1^1, \mathbf{G}_1^2, \mathbf{G}_1^3$ and the corresponding mirror planes of the triangle as $\theta_1, \theta_2, \theta_3$ respectively, see Fig.~\ref{fig:triangular_cluster}.

\begin{figure*}[ht!]
    \begin{center}
        \includegraphics[width=1\textwidth]{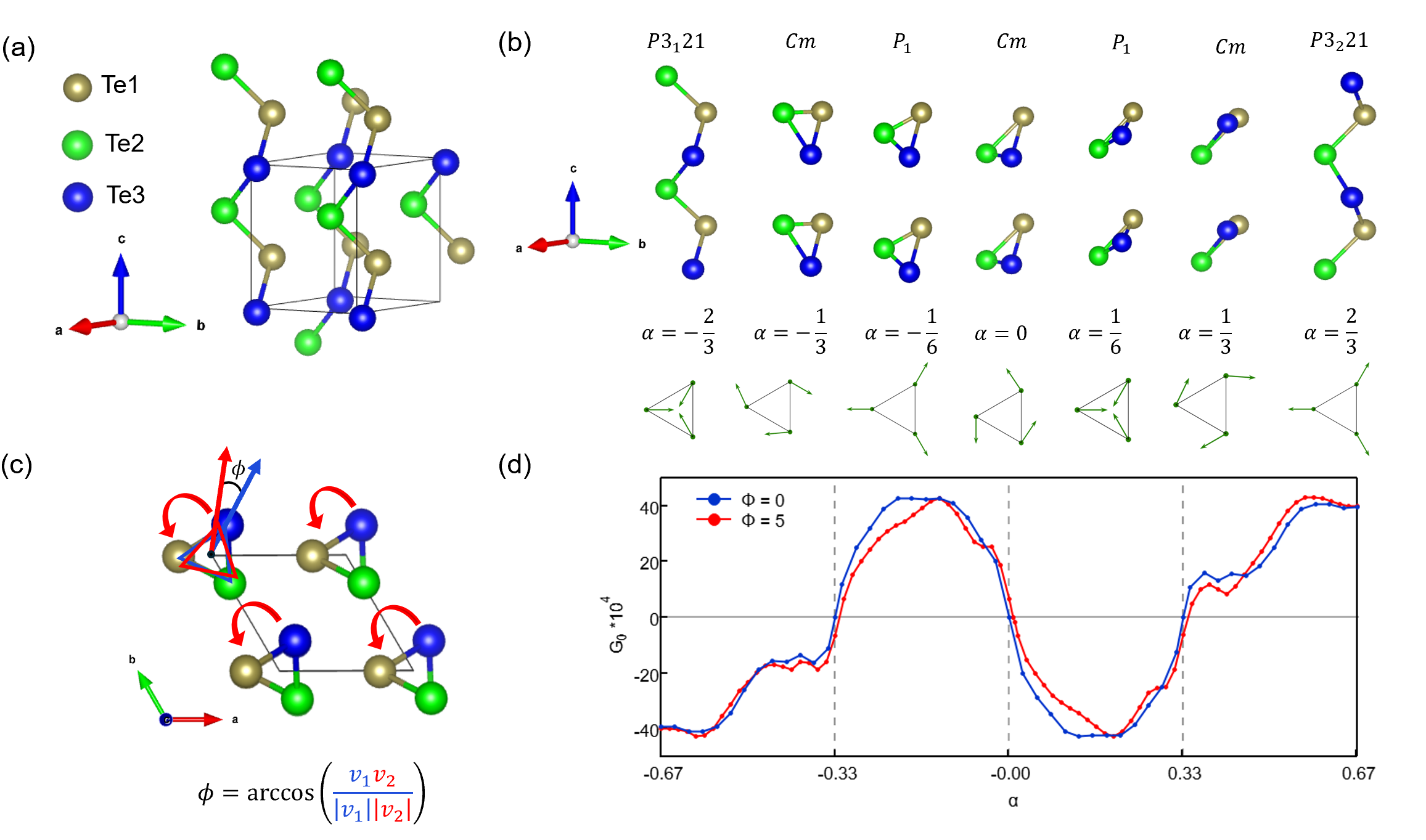}
        \caption{(a) Crystal structure of chiral $P3_121$ tellurium, where the three sublattices 1, 2, and 3 are differentiated as gold, green, and blue, respectively. (b) Artificial deformation pathway connecting the right- and left-handed enantiomers. Sublattice 2 is moved downward along the $z$ axis to the height of sublattice 3, and subsequently sublattice 3 is raised upward to the original height of  sublattice 2, $z=2/3$. The parameter $\alpha$ is defined in Eqns.~\ref{eq:sublattice2} and \ref{eq:sublattice3}. For $\alpha=-1/3$, $0$ and $1/3$, which occurs when two sublattices have the same $z$ value, the system is achiral with $Cm$  symmetry, and thus $\tilde{G}_0$ must pass through zero three times. There are intermediate chiral structures at $\alpha = \pm 1/6$ for which the magnitude of the chiral order parameter is equal to that of the enantiomers, as this is a helical structure compressed to half of the unit cell length. (c) Sketch of the helix rotation, introduced to break the mirror symmetry at $\alpha=-1/3$, $0$ and $1/3$ so that the system remains chiral along the entire pathway.  (d) $\tilde{G}_0$ as a function of $\alpha$ along the pathway in (b), for the untwisted helix (blue line) and for the helix twisted at an angle of $\phi = 5^\circ$ (red line).}
        \label{fig:path_w_wo_twist}
    \end{center}
\end{figure*}

We now write down the conditions for chirality in terms of the angles, $\theta_i$, noting that all mirror planes must be broken to have a chiral configuration. First, we recall that electric toroidal dipoles are axial vectors, so that any component parallel to a mirror plane changes sign under a mirror operation, whereas perpendicular components are unaffected.   Thus, by inspection, we see that the conditions for preserving the symmetry $M_1$ are as follows:

\begin{equation}
\begin{gathered}
\theta_1 = \pm\tfrac{\pi}{2} + 2m\pi 
  \quad \text{and}\quad  \theta_2 + \theta_3 = \pi + 2n\pi, \\
\text{where}\quad m,n\in\mathbb{Z}
\end{gathered}
\end{equation}
These conditions for preserving $M_1$ mirror symmetry can be rewritten as:
\begin{equation}
\begin{gathered}
\cos\!\textstyle\sum_i\theta_i = 0 
  \quad \text{and}\quad  \cos\tfrac{\theta_2+\theta_3}{2} = 0.
\end{gathered}
\end{equation}
Similarly, the conditions for preserving  $M_2$ symmetry are
\begin{equation}
\begin{gathered}
\cos\!\textstyle\sum_i\theta_i = 0 
  \quad \text{and}\quad  \cos\tfrac{\theta_3+\theta_1}{2} = 0,
\end{gathered}
\end{equation}
and $M_3$ symmetry is preserved when
\begin{equation}
\begin{gathered}
\cos\!\textstyle\sum_i\theta_i = 0 
  \quad \text{and}\quad  \cos\tfrac{\theta_1+\theta_2}{2} = 0.
\end{gathered}
\end{equation}
Since only one of the mirrors must be preserved in order for the system to be achiral, the conditions for the system to be achiral are then
\begin{equation}
\begin{gathered}
\cos\!\textstyle\sum_i\theta_i = 0 
\quad \text{and} \quad   
\cos\tfrac{\theta_1+\theta_2}{2}
\cos\tfrac{\theta_2+\theta_3}{2}
\cos\tfrac{\theta_3+\theta_1}{2} = 0.
\end{gathered}
\end{equation}

Expanding the product of cosines, we obtain
\begin{equation}
\begin{gathered}
\cos\tfrac{\theta_1+\theta_2}{2}
\cos\tfrac{\theta_2+\theta_3}{2}
\cos\tfrac{\theta_3+\theta_1}{2} 
= \tfrac{1}{4}\!\left(\cos\!\textstyle\sum_i\theta_i
  + \textstyle\sum_i\cos\theta_i\right).
\end{gathered}
\end{equation}
So, the achirality conditions reduce to
\begin{equation}
\cos\!\textstyle\sum_i\theta_i = 0  \quad\text{and} \quad 
\textstyle\sum_i\cos\theta_i = 0.
\label{eq:achiral_condition}
\end{equation}
Conversely, the system is chiral when {\it either} $\cos\!\textstyle\sum_i\theta_i$ or $\textstyle\sum_i\cos\theta_i$ is non-zero.
 We therefore define a new, two-component quantity, $\mathcal{G}$, as 
\begin{align}
    \mathcal{G} = \frac{1}{3}\left(\sum_i \cos\theta_i,\quad   \cos\sum_i \theta_i\right),
    \label{eq:complex_measure}
\end{align}
and next explore its suitability as a chirality measure. 
See Supplemental Materials for additional details on the derivation. 

First, we note that the first component of $\mathcal{G}$, $\sum_i \cos\theta_i$, is proportional to the conventional pseudoscalar order parameter $\tilde{G}_0$, which we introduced above. Next, we plot the second component as dashed lines along the same enantiomer conversion pathways in Fig.~\ref{fig:complex_chirality_measure}. We see that, like $\tilde{G}_0$,  the second component varies continuously with respect to the system parameters $\theta_1, \theta_2, \theta_3$ and has equal and opposite values for the enantiopairs. This can be seen for the general case as follows: under a mirror reflection about the perpendicular bisector of the triangle passing through one site, 
\begin{align}
    \begin{pmatrix}
        \theta_1 \\
        \theta_2 \\
        \theta_3
    \end{pmatrix}
    \mapsto
    \begin{pmatrix}
        \pi - \theta_1 \\
        \pi - \theta_2 \\
        \pi - \theta_3
    \end{pmatrix},
\end{align}
so that:
\begin{align}
    \mathcal{G}(\theta_1, \theta_2, \theta_3)
    \mapsto
    \mathcal{G}(\pi - \theta_1, \pi - \theta_2, \pi - \theta_3)
    = - \mathcal{G}(\theta_1, \theta_2, \theta_3) \quad .
\end{align}
Importantly, we see that inclusion of the second component ensures that $\mathcal{G} = 0$ if and only if the system is achiral.

\section{Tellurium}

To explore the relevance of the chirality measures $\tilde{G}_0$ and $\mathcal{G}$ in a real material, we next use density functional theory to calculate these quantities for both enantiomers of chiral crystalline tellurium, as well as for intermediate structures that map one enantiomer to the other. The structure of right-handed $P3_121$ tellurium is depicted in Fig~\ref{fig:path_w_wo_twist}(a) with the Te atoms on the first, second, and third sublattices shown in gold, green, and blue, respectively. We note that Te is not ferrochiral, in the sense that it does not undergo a symmetry-lowering phase transition from a high-symmetry achiral phase, and its two enantiomers belong to different space groups \cite{GomezOrtiz2026}. It is a convenient choice for comparison with our model calculations, however, since its three-fold screw axis guarantees a triangle of atoms within each unit cell on projecting into the $a-b$ plane.

\subsection{Converting between the enantiomers along a pathway that passes through achiral intermediates}

Since there is no known physical pathway connecting one enantiomer of Te to the other, we create the artificial deformation path depicted in Fig.~\ref{fig:path_w_wo_twist}(b). From the right-handed $P3_121$ chiral structure, the second tellurium atom is lowered from $z_2 = 2/3$ to $z_2 = 0$.  Subsequently, the third atom is raised from  $z_3 = 0$ to $z_3 =  2/3$, yielding the left-handed $P3_221$ structure. 

We parameterize this pathway by a parameter $\alpha$ based on the $z$ coordinate of sublattice 2 for the first half of the pathway and that of sublattice 3 for the second half of the pathway: 
\begin{align}
    \alpha &= -z_2 \quad \text{for } \alpha \leq 0 \label{eq:sublattice2} \\
    \alpha &=   z_3 \quad \text{for } \alpha > 0 \label{eq:sublattice3}
\end{align}
Here, $z_2$ and $z_3$ are in fractional coordinates and $\alpha$ ranges from $-2/3$ to $2/3$. For $\alpha = -1/3$, $0$ and $1/3$ the structure has achiral $Cm$ symmetry, as shown in Fig.~\ref{fig:path_w_wo_twist}(b).
For each structure along the path, we use density functional theory to relax the electronic subsystem, then extract the local electric toroidal dipoles, $w_t^{111}$ on each atom. We then use Eqns.~\ref{eq:site_G0} and \ref{eq:complex_measure} to calculate $\tilde{G}_0$ and / or $\mathcal{G}$ from the $x$ and $y$ components of the DFT-calculated electric toroidal dipoles.

This pathway crosses through three achiral structures, and thus the chiral parameter must cross through zero three times. At $\alpha = \pm 1/6$ there are intermediate chiral structures, which have equal magnitude of chirality as the enantiomers shown in  Fig.~\ref{fig:path_w_wo_twist}(b). By inspection, we see that these correspond to compressed helical structures. In Fig. 4 (d) we show with the blue line the calculated value of $\tilde{G}_0$ along the described pathway, where at $\alpha= -1/3$, $0$ and $1/3$, the structure is achiral and $\tilde{G}_{0}=0$ as expected. As in the model case, for this scenario, in which the enantiomers are connected via achiral intermediates, $\tilde{G}_{0}$ provides an appropriate measure of the amount of chirality. 

\subsection{Converting between the enantiomers along a chiral pathway}

Next, we follow the same inter-conversion pathway between the enantiomers, after first introducing a twist of the helices around the $z$ axis, as shown in Fig.\ref{fig:path_w_wo_twist}(c). This has the effect of breaking the mirror symmetry that previously occurred at $\alpha = -1/3$, $0$ and $1/3$, and reducing the symmetry at those points from achiral $Cm$ to chiral $P1$, so that the system remains chiral along the entire pathway.  Consequently, in the presence of this symmetry-breaking twist, the two enantiomers are connected via a deformation pathway that does not pass through an achiral reference state. 

We plot the value of $\tilde{G}_{0}$ extracted from the $x$ and $y$ components of the DFT-calculated electric toroidal dipole for a twist angle of $5^\circ$ as the red line in Fig.~\ref{fig:path_w_wo_twist}(d). In the presence of the helical rotation, where $\theta = 5$ the structure never passes through an achiral state, but we still find that $\tilde{G}_{0}^{'}=0$ for  $\alpha = -0.325 $, $\alpha = 0.0082$, and $\alpha = 0.344$, when the structure is chiral with P1 symmetry. Therefore, $\tilde{G}_{0}^{'}$ no longer acts a good order parameter in the presence of a helical twist.

\begin{figure}[!htbp ]
    \begin{center}
        \includegraphics[width=0.5\textwidth]{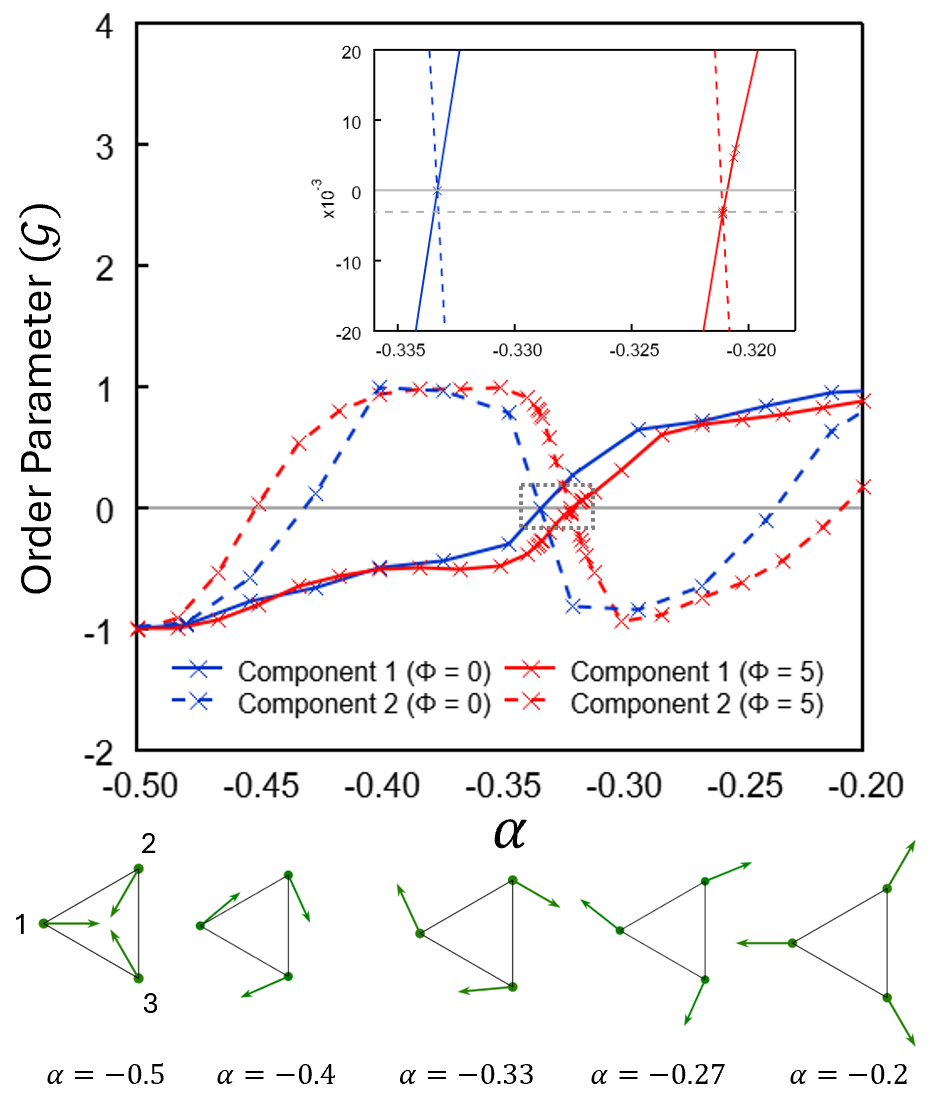}
        \caption{The two-component metric for chirality, $\mathcal{G}$, is plotted for a portion of the DFT pathway from $\alpha = -0.5$ to $\alpha = -0.2$ in which the configuration of G$_1$ moments match the trajectory of the idealized Pathway 1 shown in Fig.~\ref{fig:complex_chirality_measure}(a). Component (1) is plotted as a solid line and component (2) is plotted as a dashed line. The blue (red) lines represent $\mathcal{G}$ for the untwisted (twisted) helix.  The inset shows an expanded view of the intersections of components (1) and (2) for the twisted and untwisted structures. The two components equal zero simultaneously for the achiral structure of the untwisted helix at $\alpha = 1/3$, but are never simultaneously zero for the twisted helix. The two-component metric for chirality, $\mathcal{G}$, does not suffer from the false zero problem.}
        \label{fig:chirality_measure_DFT}
    \end{center}
\end{figure}

Finally, we extract the second component of $\mathcal{G}$ from the $x$ and $y$ components of our DFT-calculated electric toroidal dipole moments, to determine if the $\mathcal{G}$ parameter addresses the false zero problem for crystal tellurium. We define the angles $\theta_i$ in the $x-y$ plane. We plot both components of $\mathcal{G}$ for the original pathway (solid lines) and twisted pathway (dashed lines) for $-0.5 < \alpha < 0.2$ (corresponding to an outward to inward monopolar arrangement of electric toroidal dipole moments) in Fig.\ref{fig:chirality_measure_DFT}, with an expanded view of the region around $\mathcal{G}=0$ ($-0.34 < \alpha < -0.31$) in Fig.\ref{fig:chirality_measure_DFT} shown in the inset. 

The components for the structure without (with) a twisted helix are plotted as blue (red) lines, where the first (second) components of the two-component order parameter $\mathcal{G}$ are plotted as solid (dashed) lines.  As expected, both components of $\mathcal{G}$ are zero for the untwisted structure at $\alpha=1/3$ when the structure is achiral.  For the twisted structure, in contrast, the two components of $\mathcal{G}$  are never simultaneously zero throughout the pathway.  

%%%%%%%%%%%%%%%%%%
%%% Discussion %%%
%%%%%%%%%%%%%%%%%%

\section{Discussion}

A naturally desirable property of a chiral order parameter is that it should take values of opposite sign for a given enantiopair and vary continuously with respect to the system’s parameters. For any chiral system, a path can be constructed between enantiomers that does not pass through an achiral reference state. Indeed, Fig.~\ref{fig:path_w_wo_twist} demonstrates such a case.  If one can connect a given enantiopair without passing through an achiral state by tuning a continuous parameter, there should exist a parameter value for which the system is chiral yet the order parameter is exactly zero \cite{weinberg2000chirality}.  We have demonstrated two cases where $\tilde{G}_0 = 0$ for a chiral structure. Our results indicate that $\tilde{G}_0$ cannot act as a continuous chiral order parameter when the system does not pass through an achiral reference phase. This is an example of the false chiral zero problem  which is known to affect pseudo-scalar chirality measures \cite{kurt1997fuzzy, weinberg2000chirality, vavilin2022multidimensional}; we have demonstrated that creating pseudo-scalar chirality measures from electric toroidal multipoles does not avoid this problem.

In order to avoid obtaining a false zero for a chiral structure, we have introduced the concept of a two-component chiral order parameter ($\mathcal{G}$), and defined it for the cluster system shown in Fig.~\ref{fig:triangular_cluster}. As we show in Fig.~\ref{fig:complex_chirality_measure}, the combination of two components, each of which is an independent quantitative measure of the chiral symmetry breaking, is sufficient to produce a chirality measure which is zero if and only if the system is achiral. e have generated a multidimensional chirality measure for our simple model system where each site only has one degree of freedom. Since crystalline solids often possess additional degrees of freedom or additional independent sites, our definition of $\mathcal{G}$ is not straightforwardly generalizable. However, it demonstrates the utility of multidimensional chiral order parameters in general, which could incorporate higher-rank electric toroidal multipoles whose microscopic relevance to chirality has recently been demonstrated \cite{Kato2025,Oiwa2025,Hirakida2025}.

We verify the two-component order parameter by calculating it from the of $G_1$ extracted from density functional theory for the twisted and untwisted structures. We find that for density functional theory values, the two-component chirality metric still holds as an order parameter for chirality, as the two components of the metric are simultaneously zero if and only if the structure is achiral. At least one component of $\mathcal{G}$ remains non-zero for the entirety of the chirally connected twisted pathway, and therefore does not suffer from the false zero problem which renders $G_0$ an inadequate order parameter. 

%%%%%%%%%%%%%%%%%%%%%%%
%%% Acknowledgments %%%
%%%%%%%%%%%%%%%%%%%%%%%

\begin{acknowledgments}
Use was made of computational facilities at the Swiss National Supercomputing center (CSCS) and the Euler cluster. This research was funded by ETH Zurich and the Swiss National Science Foundation (SNSF) under grant numbers TMPFP2\_234033 and 225790. For the purpose of open access, a CC BY public copyright license is applied to any author accepted manuscript (AAM) version arising from this submission. M. K. acknowledges support from JSPS KAKENHI Grant Number JP25K23368. C. P. R. acknowledges support from the project FerrMion of the Ministry of Education, Youth and Sports, Czech Republic, co-funded by the European Union (CZ.02.01.01/00/22 008/0004591).  SB acknowledges funding support from the Industrial Research and Consultancy Centre (IRCC) Seed Grant (RD/0523-IRCCSH0-018) and the INSPIRE Research Grant (project code RD/0124-DST0030-002). 
\end{acknowledgments}

\section*{Data and code availability}

\noindent{}Computational data (DFT input and output files) and postprocessing codes will be made available upon journal publication.  

\appendix
\setcounter{equation}{0}
\renewcommand{\theequation}{A\arabic{equation}}

\section{Derivation of the Two-Component Chirality Metric ($\mathcal{G}$)}
\label{app:chirality-metric}

Here we provide some additional details for the derivation of the two-component chirality metric in Eq. 14. 

The electric toroidal dipole is an axial vector which changes sign under a mirror operation, whereas a vector perpendicular to the mirror plane is unaffected by the mirror. Thus, to preserve $M_1$, we have the conditions
\begin{align}
  \theta_1 &= \pm\frac{\pi}{2} + 2m\pi, \label{eq:A1} \\
  \theta_2 + \theta_3 &= \pi + 2n\pi. \label{eq:A2}
\end{align}
To simplify this further, we can divide both sides of Eq.~\eqref{eq:A2} by two and take the cosine of each side:
\begin{equation}
  \cos\!\left(\frac{\theta_2 + \theta_3}{2}\right) = \cos\!\left(\frac{\pi}{2} + n\pi\right).
\end{equation}
Using $\cos(x) = \cos(x + 2\pi k)$ for any integer $k$, we can write
\begin{equation}
  \frac{\theta_2 + \theta_3}{2} = \frac{\pi}{2} + 2n'\pi.
\end{equation}
When $n$ is even,
\begin{equation}
  \frac{\theta_2 + \theta_3}{2} = \frac{\pi}{2} + 2n\pi \equiv \frac{\pi}{2} \pmod{2\pi},
\end{equation}
so $\cos\!\bigl((\theta_2 + \theta_3)/2\bigr) = \cos(\pi/2) = 0$. 

When $n$ is odd,
\begin{equation}
  \frac{\theta_2 + \theta_3}{2} = \frac{\pi}{2} + (2n+1)\pi = \frac{3\pi}{2} + 2n\pi \equiv \frac{3\pi}{2} \pmod{2\pi},
\end{equation}
and $\cos\!\bigl((\theta_2 + \theta_3)/2\bigr) = \cos(3\pi/2) = 0$. Therefore $\cos(\pi/2 + n\pi) = 0$ for all integers $n$ and as a condition for preserving $M_1$ we obtain
\begin{equation}
  \cos\!\left(\frac{\theta_2 + \theta_3}{2}\right) = 0.
\end{equation}

Similar conditions can be written for the preservation of $M_2$ and $M_3$. We can write the product of these conditions, which will be zero for an achiral configuration: 
\begin{equation}
  P = \cos\!\left(\frac{\theta_1 + \theta_2}{2}\right)
      \cos\!\left(\frac{\theta_2 + \theta_3}{2}\right)
      \cos\!\left(\frac{\theta_1 + \theta_3}{2}\right).
\end{equation}
First, we will look at the first two factors and take both the sum and difference of the angles:
\begin{align}
  \frac{\theta_1 + \theta_2}{2} + \frac{\theta_2 + \theta_3}{2}
    &= \theta_2 + \frac{\theta_1 + \theta_3}{2}, \\
  \frac{\theta_1 + \theta_2}{2} - \frac{\theta_2 + \theta_3}{2}
    &= \frac{\theta_1 - \theta_3}{2}.
\end{align}
Using the trigonometric identity $\cos(a)\cos(b) = \frac{1}{2}\bigl[\cos(a+b) + \cos(a-b)\bigr]$, we have
\begin{align}
  \cos\!\left(\frac{\theta_1 + \theta_2}{2}\right)
  \cos\!\left(\frac{\theta_2 + \theta_3}{2}\right)
  &= \frac{1}{2}\biggl[
      \cos\!\left(\theta_2 + \frac{\theta_1 + \theta_3}{2}\right) \nonumber \\
  &\quad + \cos\!\left(\frac{\theta_1 - \theta_3}{2}\right)
    \biggr].
\end{align}
Multiplying by the other factor of the product
\begin{align}
  P &= \frac{1}{2}\biggl[
      \cos\!\left(\theta_2 + \frac{\theta_1 + \theta_3}{2}\right)
      \cos\!\left(\frac{\theta_1 + \theta_3}{2}\right) \nonumber \\
  &\quad + \cos\!\left(\frac{\theta_1 - \theta_3}{2}\right)
      \cos\!\left(\frac{\theta_1 + \theta_3}{2}\right)
    \biggr].
\end{align}
For each term, we can use the product to sum identity again:
\begin{align}
  \text{Term 1: } &
  \cos\!\left(\theta_2 + \frac{\theta_1 + \theta_3}{2}\right)
  \cos\!\left(\frac{\theta_1 + \theta_3}{2}\right) \nonumber \\
  &\quad = \frac{1}{2}\bigl[\cos(\theta_1 + \theta_2 + \theta_3) + \cos\theta_2\bigr], \\
  \text{Term 2: } &
  \cos\!\left(\frac{\theta_1 - \theta_3}{2}\right)
  \cos\!\left(\frac{\theta_1 + \theta_3}{2}\right) \nonumber \\
  &\quad = \frac{1}{2}\bigl[\cos\theta_1 + \cos\theta_3\bigr].
\end{align}

Combining and simplifying terms, we obtain the final sum
\begin{equation}
  P = \frac{1}{4}\left(\cos\sum_i \theta_i + \sum_i \cos\theta_i\right),
\end{equation}
Which we then write as a two-component parameter, where both components must be zero for an achiral structure:
\begin{equation}
  \mathcal{G} =  \left(\cos\sum_i \theta_i,\; \sum_i \cos\theta_i\right).
\end{equation}

%%%%%%%%%%%%%%%%%%%%
%%% Bibliography %%%
%%%%%%%%%%%%%%%%%%%%

\twocolumngrid

\bibliography{Bibliography.bib,Nicola.bib}

\end{document}